\documentclass[pdflatex,sn-nature]{sn-jnl}% Style for submissions to Nature Portfolio journals
\usepackage{graphicx}%
\usepackage{multirow}%
\usepackage{amsmath,amssymb}%
\usepackage{lmodern}      % replaces default cmr with scalable version
\usepackage{newtxtext,newtxmath}  % Springer template fonts
\usepackage[title]{appendix}%
\usepackage{xcolor}%
\usepackage{textcomp}%
\usepackage{manyfoot}%
\usepackage{booktabs}%
\usepackage{algorithm}%
\usepackage{algorithmicx}%
\usepackage{algpseudocode}%
\usepackage{listings}%
\usepackage{hyperref}
\let\orcidlogo\relax
\usepackage{orcidlink}
\newcommand{\rorid}[1]{\href{https://ror.org/#1}{\textcolor{blue}{ROR:#1}}}
\usepackage[scr=rsfso]{mathalfa}
\usepackage[authormarkup=none,markup=underlined]{changes}
\definechangesauthor[name={TP}, color=orange]{tp}
\definechangesauthor[name={LP}, color=green]{lp}
\definechangesauthor[name={BW}, color=purple]{bw}

\begin{document}

\title[Article Title]{NeXus as a Community Standard for Data Interoperability in Experimental Materials Science}

% Alternative titles:
% NeXus as a Semantic Interoperability Layer between Experiments and Materials Science Data Platforms
% Making Experimental Data Interoperable Across Materials Science with NeXus
% Redesign of NeXus as an overarching data standard for experiments in material science

\author[1]{\fnm{Markus} \sur{K\"uhbach}\orcidlink{0000-0002-7117-5196}}
\equalcont{These authors contributed equally to this work.}
\author[1,2]{\fnm{Lukas} \sur{Pielsticker}\orcidlink{0000-0001-9361-8333}}
\equalcont{These authors contributed equally to this work.}
\author[1]{\fnm{Rubel} \sur{Mozumder}\orcidlink{0009-0007-5926-6646}}
\author[1,3]{\fnm{Florian} \sur{Dobener}\orcidlink{0000-0003-1987-6224}}
\author[1,4]{\fnm{Carola} \sur{Emminger}\orcidlink{0000-0003-4793-1809}}
\author[1,4]{\fnm{Ron} \sur{Hildebrandt}\orcidlink{0000-0001-6932-604X}}
\author[1,5]{\fnm{Sherjeel} \sur{Shabih}\orcidlink{0009-0008-6635-4465}}
\author[6]{\fnm{Aaron S.} \sur{Brewster}\orcidlink{0000-0002-0908-7822}}
\author[7]{\fnm{Peter C.Y.} \sur{Chang}\orcidlink{0000-0001-8260-0138}}
\author[8]{\fnm{Herbert J.} \sur{Bernstein}\orcidlink{0000-0002-0517-8532}}
\author[9]{\fnm{Benjamin} \sur{Watts}\orcidlink{0000-0003-2330-2338}}
\author[10]{\fnm{Ray} \sur{Osborn}\orcidlink{0000-0001-9565-3140}}
\author[11]{\fnm{Pete R.} \sur{Jemian}\orcidlink{0000-0002-7243-0275}}
\author[12]{\fnm{Fernan} \sur{Saiz}\orcidlink{0000-0001-8565-8044}}
\author[13]{\fnm{Wout} \sur{de Nolf}\orcidlink{0000-0003-2258-9402}}
\author[14]{\fnm{Paul A.} \sur{Millar}\orcidlink{0000-0002-3957-1279}}
\author[15]{\fnm{Tanmay} \sur{Kulkarni}\orcidlink{0009-0005-3488-6721}}
\author[13]{\fnm{Giannis} \sur{Koumoutsos}\orcidlink{0009-0000-6215-8493}}
\author[15]{\fnm{Michael} \sur{Krieger}\orcidlink{0000-0003-1480-9161}}
\author[1]{\fnm{Berfin} \sur{G\"uner}\orcidlink{0009-0004-0299-2602}}
\author[3]{\fnm{Martin} \sur{Aeschlimann}\orcidlink{0000-0003-3413-5029}}
\author[16]{\fnm{Ralph} \sur{Ernstorfer}\orcidlink{0000-0001-6665-3520}}
\author[2]{\fnm{Mark} \sur{Greiner}\orcidlink{0000-0002-4363-7189}} %orcid unclear
\author[4]{\fnm{Marius} \sur{Grundmann}\orcidlink{0000-0001-7554-182X}}
\author[17]{\fnm{Tam{\'a}s} \sur{Haraszti}\orcidlink{0000-0002-7095-4358}}
\author[2]{\fnm{Walid} \sur{Hetaba}\orcidlink{0000-0003-4728-0786}}
\author[1]{\fnm{Lauri} \sur{Himanen}\orcidlink{0000-0002-3130-8193}}
\author[18]{\fnm{Tommaso} \sur{Pincelli}\orcidlink{0000-0003-2692-2540}}
\author[3, 18]{\fnm{Laurenz} \sur{Rettig}\orcidlink{0000-0002-0725-6696}}
\author[1]{\fnm{Markus} \sur{Scheidgen}\orcidlink{0000-0002-8038-2277}}
\author[3]{\fnm{Chris} \sur{Sturm}\orcidlink{0000-0001-8664-236X}}
\author[1]{\fnm{Jos{\'e} A.} \sur{M{\'a}rquez}\orcidlink{0000-0002-8173-2566}}
\author[1,19]{\fnm{Sandor} \sur{Brockhauser}\orcidlink{0000-0002-9700-4803}}
\author[1]{\fnm{Claudia} \sur{Draxl}\orcidlink{0000-0003-3523-6657}} %solgroup affiliation?
\author[1,5]{\fnm{Christoph T.} \sur{Koch}\orcidlink{0000-0002-3984-1523}}
\author*[15]{\fnm{Heiko B.} \sur{Weber}\orcidlink{0000-0002-6403-9022}}
\email{heiko.weber@fau.de}

%Lev Ginzburg %https://orcid.org/0000-0001-8929-1040, %discuss
%Theodore Chang %https://orcid.org/0000-0002-4911-0230, %discuss
%Andrea %https://orcid.org/0000-0001-9280-7431
%Carlos %https://orcid.org/0000-0001-5576-8496
%Luca %https://orcid.org/0000-0001-5099-3029

\affil[1]{\orgdiv{Department of Physics and CSMB}, \orgname{Humboldt-Universität zu Berlin}, \orgaddress{\street{Zum Großen Windkanal 2}, \postcode{12489} \city{Berlin}, \country{Germany}} \rorid{01hcx6992}}
\affil[2]{\orgdiv{Department Heterogeneous Reactions}, \orgname{Max Planck Institute for Chemical Energy Conversion}, \orgaddress{\street{Stiftstraße 34-36}, \postcode{45470} \city{Mülheim an der Ruhr}, \country{Germany}}, \rorid{01y9arx16}}
\affil[3]{\orgdiv{Department of Physics and Research Center OPTIMAS}, \orgname{RPTU Kaiserslautern-Landau}, \orgaddress{\street{Erwin-Schrödinger-Straße 46},  \city{Kaiserslautern}, \postcode{67663}, \country{Germany}}, \rorid{01qrts582}}
\affil[4]{\orgdiv{Felix Bloch Institute for Solid State Physics}, \orgname{Leipzig University}, \orgaddress{\street{Linn\'estraße 5}, \postcode{04103} \city{Leipzig}, \country{Germany}}, \rorid{03s7gtk40}}
\affil[5]{\orgdiv{Department of Physics}, \orgname{Humboldt-Universität zu Berlin}, \orgaddress{\street{Newtonstraße 15}, \postcode{12489} \city{Berlin}, \country{Germany}} \rorid{01hcx6992}} %discussion
\affil[6]{\orgdiv{Molecular Biophysics and Integrated Bioimaging Division}, \orgname{Lawrence Berkeley National Laboratory}, \orgaddress{\street{1 Cyclotron Road}, \city{Berkeley}, \postcode{94720}, \state{California}, \country{USA}}, \rorid{02jbv0t02}}
\affil[7]{\orgname{Diamond Light Source Ltd}, \orgaddress{\street{Diamond House, Harwell Science and Innovation Campus}, \city{Didcot}, \state{Oxfordshire}, \postcode{OX11 0DE}, \country{United Kingdom}}, \rorid{05etxs293}}
\affil[8]{\orgname{Fresh Pond Research Institute}, 
\orgaddress{\street{c/o 11 Riverside Dr Apt 5ue}, \city{New York}, \postcode{10023}, \state{New York}, \country{USA}}} %, \rorid{????}}
\affil[9]{\orgname{Paul Scherrer Institut (PSI)}, \orgaddress{\street{Forschungsstrasse 111}, \postcode{5232} \city{Villigen-PSI}, \country{Switzerland}}, \rorid{03eh3y714}}
\affil[10]{\orgdiv{Materials Science Division}, \orgname{Argonne National Laboratory}, \orgaddress{\street{9700 S. Cass Avenue}, \city{Lemont}, \postcode{60439}, \state{Illinois}, \country{USA}}, \rorid{05gvnxz63}}
\affil[11]{\orgdiv{Advanced Photon Source}, \orgname{Argonne National Laboratory}, \orgaddress{\street{9700 S. Cass Avenue}, \city{Lemont}, \postcode{60439}, \state{Illinois}, \country{USA}}, \rorid{05gvnxz63}}
\affil[12]{\orgdiv{Computing Division}, \orgname{ALBA Synchrotron}, \orgaddress{\street{Carrer de la Llum 2-26}, \city{Cerdanyola del Vallès}, \postcode{08290}, \state{Catalonia}, \country{Spain}}, \rorid{02j9n6e35}}
\affil[13]{\orgdiv{Data Automation Unit}, \orgname{European Synchrotron Radiation Facility (ESRF)}, \orgaddress{\street{71 Avenue des Martyrs}, \city{Grenoble Cedex 9}, \postcode{38043}, \state{Auvergne-Rhône-Alpes}, \country{France}}, \rorid{02550n020}}
\affil[14]{\orgname{Deutsches Elektronen-Synchrotron DESY}, \orgaddress{\street{Notkestraße 85}, \postcode{22607}, \city{Hamburg}, \country{Germany}}, \rorid{01js2sh04}}
\affil[15]{\orgdiv{Lehrstuhl für Angewandte Physik}, \orgname{Friedrich‑Alexander‑Universität Erlangen‑Nürnberg}, \orgaddress{\street{Staudtstraße 7}, \city{Erlangen}, \postcode{91058}, \country{Germany}}, \rorid{00f7hpc57}} %translate department name?
\affil[16]{\orgdiv{Institute for Optics and Atomic Physics}, \orgname{Technische Universität Berlin}, \orgaddress{\street{Straße des 17. Juni 135}, \city{Berlin}, \postcode{10623}, \country{Germany}}, \rorid{03v4gjf40}}
\affil[17]{\orgname{DWI – Leibniz Institute for Interactive Materials}, \orgaddress{\street{Forckenbeckstraße 50}, \city{Aachen}, \postcode{52074}, \country{Germany}}, \rorid{0186h8060}}
\affil[18]{\orgdiv{Department of Physical Chemistry}, \orgname{Fritz Haber Institute of the Max Planck Society}, \orgaddress{\street{Faradayweg 4-6}, \city{Berlin}, \postcode{14195}, \country{Germany}}, \rorid{03k9qs827}}
\affil[19]{\orgdiv{}\orgname{Max Planck Institute for Human Cognitive and Brain Sciences}, \orgaddress{\street{Stephanstraße 1A}, \city{Leipzig}, \postcode{04103}, \country{Germany}}, \rorid{0387jng26}}

%\item Lehrstuhl für Angewandte Physik, Friedrich-Alexander-Universität Erlangen-Nürnberg, Staudtstr. 7, D-91058 Erlangen, Germany. %ror: 00f7hpc57
% carlos: Institute of Physics, Chinese Academy of Sciences, No.8, 3rd South Street, Zhongguancun, Haidian District, Beijing, China %ror: 05cvf7v30
%\affil*[1]{\orgdiv{Department}, \orgname{Organization}, \orgaddress{\street{Street}, \city{City}, \postcode{100190}, \state{State}, \country{Country}}, \rorid{FILLME}}


\abstract{
Research data platforms implementing the FAIR principles \cite{Wilkinson2016,Jacobsen2020,Barker2022,Goble2020} are essential for artificial intelligence-driven research. To 
realize their full potential, researchers should be provided with a unified approach for processing highly structured data. To this end, data model standards that are both domain-specific and widely adopted are sought. As a seed, we take NeXus, a trusted international (meta)data standard, so far limited to
neutron, X-ray, and muon science \cite{Könnecke2006, Könnecke2015}. We report on broadening NeXus to provide state-of-the-art data models and workflows for core techniques of experimental materials science as well as on the introduction of new capabilities to embrace modern data concepts \cite{BernersLee1999, Hogdan2021, SemanticWeb2024, Ghiringhelli2017a, Scheffler2022}. Furthermore, we describe the integration of NeXus into the NOMAD platform \cite{Scheidgen2023}, where scientists or machines can work with experimental and theory data from diverse sources. The updated NeXus-based workflow fundamentally changes how researchers work with their experimental data, uniting semantic rigor, efficient use, and data interoperability within their scientific community.
}

\keywords{NeXus, NOMAD, FAIR, research data management, data modeling, semantics, materials characterization, ontology, community agreement}



\maketitle

\section{Introduction}\label{Introduction}
%\subsection{Data Modeling challenges of FAIR Research Data Management}
There would be tremendous benefits if the entirety of research data were available and machine-readable on an overarching scale. The principles for organizing data \cite{Wilkinson2016,Jacobsen2020}, research software \cite{Barker2022}, workflows \cite{Goble2020}, and artificial intelligence tools \cite{Huerta2022} %for the upcoming fourth paradigm of science 
%\cite{Hey2009}
have been formulated as the FAIR principles (Findable, Accessible, Interoperable and Reusable). Among those, organizing interoperability is the most demanding aspect that we aim to solve for experimental physics. A wide diversity of experimental techniques and specialized methodologies, together with theory and simulation, should be aligned to generate comparable and interoperable data. While research data and its evaluation has always played a major role in experimental physics, a coherent data structure and/or treatment has been lacking. We firmly believe that, for global interoperability to succeed, every scientist should see a direct benefit from organizing data in a structured and harmonized way \cite{Vogt2025b,Bernstein2020}. Homogenized data are then the nuclei for new software tools, enhanced search functionality for both humans and machines, and new data-driven science.\newline

Here, we describe an overarching workflow for ingesting  data from physics experiments into Research Data Management (RDM) platforms. A distinctive feature of our approach is the combination of community-agreed data standards with full semantic contextualization. Our starting point is the NeXus standard \cite{Könnecke2006,Könnecke2015}, a data model originally designed for experiments in X-ray, neutron, and muon science, aiming at simplified data sharing and analysis across institutions and software platforms. The definition and maintenance of the NeXus standard is organized by the NeXus International Advisory Committee (NIAC), composed of delegates from major scientific institutes worldwide.
%The role of NIAC %as the governing body of NeXus 
Its role is ensuring technical consistency and provide long-term support, both building confidence among scientific institutions and commercial technology partners. %These stakeholders benefit from adopting a stable and widely accepted output format for their instruments, which enhances interoperability and simplifies software integration for users.\newline
The NeXus data format, already when this work started, provided a robust and extensible metadata infrastructure. %suitable as an exchange format within the community.
It offered a structure capable of expressing experimental context, data types, physics dimensions, and metadata relationships. 

NeXus defines ``base classes" to represent experimental concepts (e.g., \verb|NXinstrument|, \verb|NXdetector|, \verb|NXsample|).
These classes contain ``fields" and ``attributes", defining a vocabulary of terms to describe that experimental concept. Notably, fields themselves can have parametric attributes, enabling nested metadata structures \cite{Könnecke2015}. This base class model promotes reuse of concepts and composability. Base classes can be embedded within other base classes as named groups building hierarchically associated concepts. Named groups can also extend and specialize the existing base classes. With this technique, a taxonomy of base classes and of their associated fields and attributes can be built. For more information about how this specialization works in NeXus, the reader is referred to the NeXus manual \cite{NexusManual}. NeXus defines "application definitions", a set of (meta)data concepts (each of which can be required, recommended, or optional) that describe a specific experimental method. This ensures a robust relationship between data consumer and data producer.  NeXus employs a standardized set of ``unit categories" and a variety of elementary data types, including integers, floats, booleans, and strings, and arrays of these data types. Furthermore, NeXus provides standardized ways to encode measurement uncertainty or variants by allowing sibling fields with the \verb|_errors| suffix representing measurement uncertainty or variance. The typical serialization format for NeXus files is HDF5 \cite{Hfive,Collette2008}. NeXus groups are mapped to HDF5 groups, NeXus fields to HDF5 datasets, and NeXus attributes to HDF5 attributes. Being originally a schematic data exchange format, the enhanced demand of FAIRness required  a more rigorous semantic organization of these data with persistent identifiers (URI) for each concept. This modernization started with NeXus Ontology v1 \cite{NeXusOntologyVersionOne} translating NeXus Definition Language (NXDL) specifications into OWL (Web Ontology Language) \cite{Owl}. This integration with the Semantic Web allows NeXus metadata to be linked with external ontologies and datasets. Based on this framework, we implemented a radical transformation of researchers’ data workflows by extending NeXus to broader scientific domains, redesigning its schema, and linking it to ontologies. The full impact of these features materializes in an RDM platform such as NOMAD, where the semantically structured data environment opens unprecedented scientific opportunities.

%To formalize the expectations between data producers and consumers, NeXus introduced ``application definitions".
%These are specialized schemas based on the \verb|NXentry| base class, defining which concepts and parameters are required, recommended, or optional for a specific experiment type.
%This mechanism serves as the above-mentioned contract between the data generators and the consumers.
%To manage physics dimensions, 

\section{Methods and Results}\label{Results}

\begin{figure}[!ht]
\centering
\includegraphics[width=\textwidth]{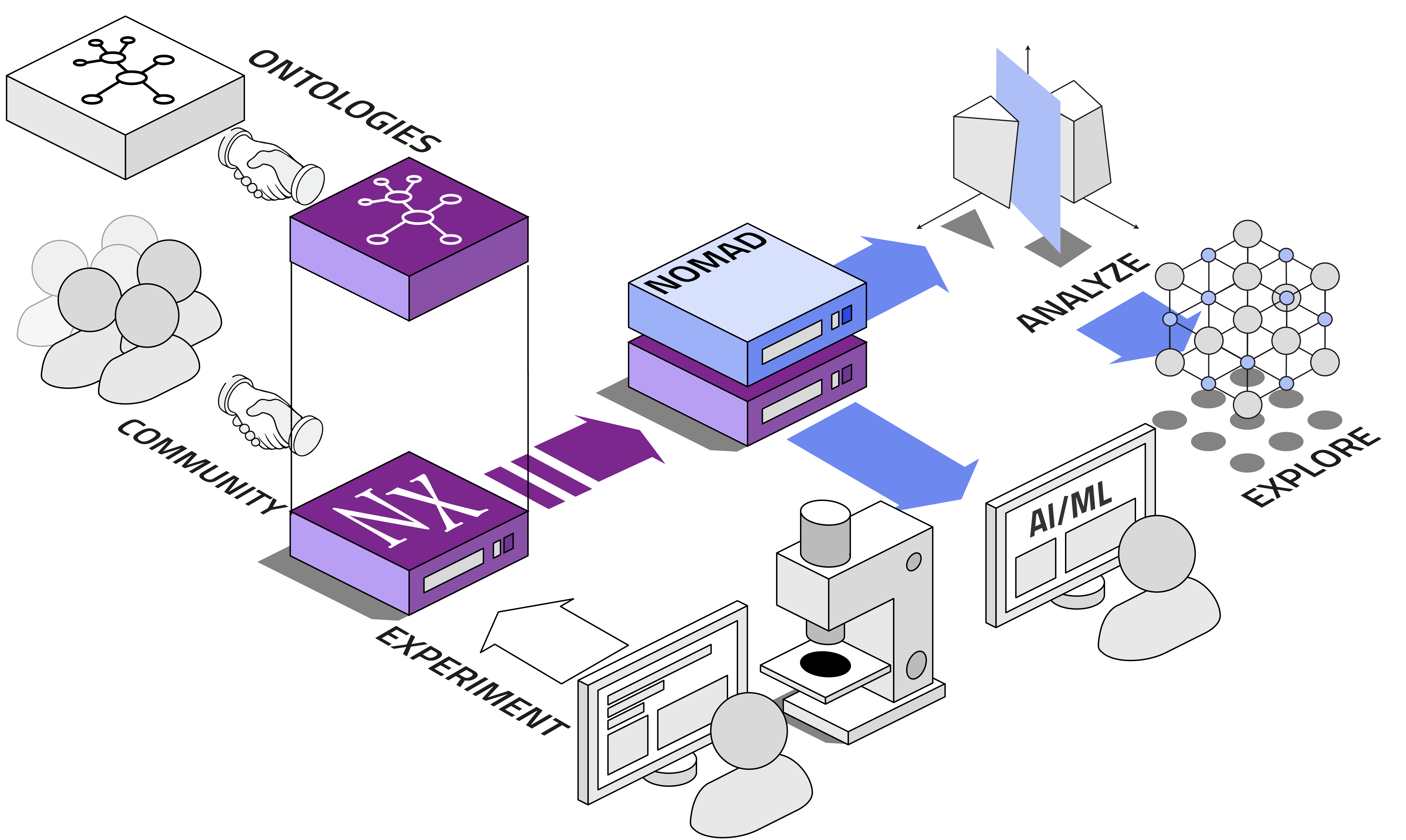}
\caption{Experimental data can be harmonized using NeXus as a community-agreed upon standard. The NeXus Ontology acts as an interface between the materials science and the semantic web technology communities by allowing connections to other ontologies. Using NeXus as a pipeline for lossless injection into the NOMAD RDM platform allows for interoperability with other data from materials science. The full functionality of NOMAD including data exploration and visualization as well as refined analysis tools can now be applied to data from various sources. In particular, users of AI tools can benefit.}
\label{fig:workflow}
\end{figure}

% \subsection{Enhancing the NeXus modeling capabilities}
Several conceptual changes were introduced to the NeXus standardization framework.  Figure \ref{fig:workflow} summarizes the new status, how NeXus is embedded into the workflow of an experimental scientist, and the various interfaces it provides. Broadening NeXus' scope towards a much wider field of techniques in materials science (beyond X-ray, muon, and neutron science) demanded substantial additions to the existing NeXus classes. As an example for all the additions that empower describing a wider class of experiments, we report progress in describing experimental geometries, including positions and orientations of instrument components, samples, or crystallites within a material. We overcame the old beam-focused coordinate system \cite{Willendrup2004} and enabled instead flexible local geometry descriptions (including sample-centric or beam-free experiments). The \verb|NXcoordinate_system| base class was introduced, allowing users to define custom basis vectors with explicit physical directions. It integrates seamlessly with the existing \verb|NXtransformations| base class, which uses chains of affine transformations to locate components relative to others. \verb|NXcoordinate_system| acts as a linear change-of-basis represented by a matrix whose columns are the defined basis vectors \cite{NeXusFairmatProposal}.\newline % Each node in the NeXus tree can define its own coordinate system, which is essential in complex, multi-technique or sample-centric setups where a single global coordinate system is impractical or ambiguous.\newline

Significant efforts were invested into integrating the NeXus schema into the semantic web. Building hierarchy by composition or inheritance is at the root of taxonomies. Initially, inheritance in NeXus (termed ``extending") was limited to application definitions. Now, NeXus implements single, multilevel and hierarchical inheritance \cite{Robillard2022} for both application definitions and base classes. The extending definition inherits the properties and objects of the parent definition, such as groups, fields, attributes, and symbol tables. This allows developers of NeXus definitions to build a taxonomy of classes, each of which describe components and experiments in fine detail. Note that NeXus definitions follow a templated naming scheme in which the definition name serves as a pattern governing valid instance name, different to many other ontologies. Therefore, along with introducing inheritance, the naming conventions in NeXus were tightened \cite{NeXusFairmatProposal}.\newline

\begin{figure}[!ht]
\centering
\includegraphics[width=\textwidth]{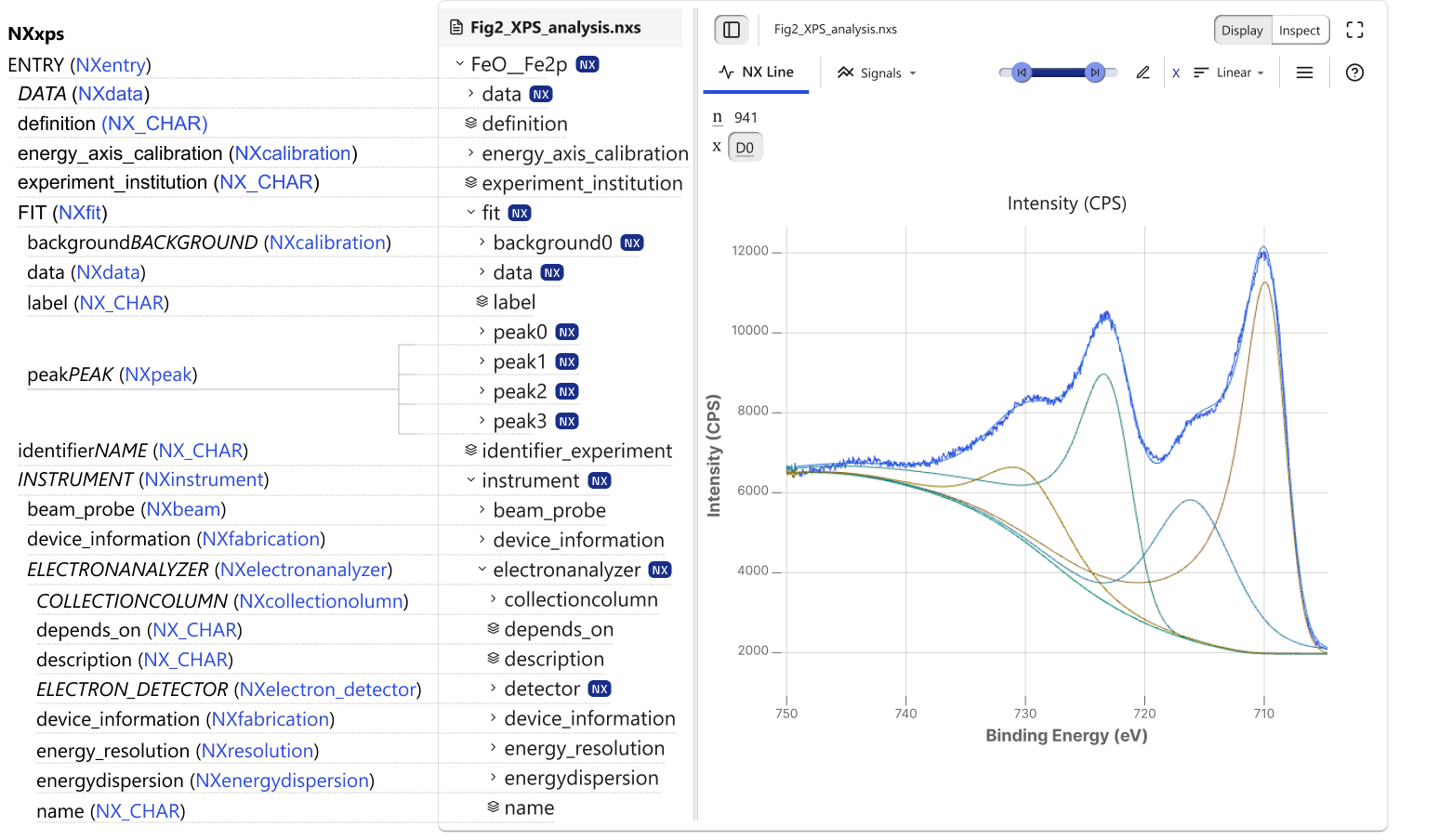}
\caption{Example implementation of a NeXus application definition and an implementation in a NeXus/HDF5 file. On the left, parts of the NeXus application definition \texttt{NXxps} (for X-ray Photoelectron Spectroscopy) are displayed; on the right, a NeXus/HDF5 file that is compliant with this application definition is shown. Italics indicate renameable, repeatable concepts. In blue, NeXus class names (for groups) and data types (for fields) are shown.}
\label{fig:nexusmapping}
\end{figure}

For using data schemas in platforms it is important to link different instances using persistent identifiers (PIDs) \cite{Hilse2006}. Therefore, functionalities for handling such identifiers were added to NeXus. These include, among others, DOI (Digital Object Identifier), URI (Unified Resource Identifier), personal identifiers like ORCID (Open Researcher and Contributor ID), and instrument or sample identifiers like IGSN (International Generic Sample Number). In the context of RDM platforms, these identifiers can be used to connect different data and metadata instances. For example, references to the used samples and instruments can be added to the experimental data, allowing users to easily navigate these relationships and avoiding duplicated storage of existing entities \cite{NeXusFairmatProposal}. Many further changes were made to the standard, for which we refer the reader towards the associated NeXus release \cite{NexusRelease2026}.
These changes and extensions of NeXus have enabled us to grow the NeXus standard beyond its original experimental communities \cite{Könnecke2006,Könnecke2015} and expand into other fields of materials characterization. We designed and standardized application definitions for several techniques from materials science and solid-state physics \cite{NeXusFairmatProposal}:
\begin{itemize}
    \item (Multi-dimensional) Photoemission Spectroscopy: \verb|NXmpes| provides one standard for experiments in photoemission spectroscopy (PES). The inherited application definition \verb|NXmpes_arpes| specializes \verb|NXmpes| for angle-resolved PES (ARPES) experiments, while \verb|NXxps| addresses researchers performing experiments with the vast majority of X-ray PES (XPS) instruments. An example NeXus dataset is shown in Figure \ref{fig:nexusmapping}.
    \item Optical Spectroscopy: \verb|NXoptical_spectroscopy| and the inherited methods \verb|NXellipsometry| and \verb|NXraman| yield standardized reporting of experiments with customizable setups of their optical beam path.
    \item Electron Microscopy: \verb|NXem| delivers one standard for scanning, transmission, and scanning transmission electron microscopy (SEM, TEM, and STEM), and related focused-ion beam capabilities. The majority of instruments on the market is covered.
    \item Atom Probe Microscopy (APM): \verb|NXapm| combines descriptions of virtually all experiments in atom probe tomography and field-ion microscopy into one standard.
\end{itemize}

The different techniques provide complementary insights on a material and its properties. They also are very different in data volumes, dimensionality of the observables, instrumental complexity, and post-processing demands. This variety of application definitions cover a significant range of solid state physics, part of which can in the future be related to theory data. For example, ARPES data might be seen side by side with band structure calculations. The developed NeXus schema are both highly-specific to their experimental technique and consistent in their semantic building blocks.

For this purpose, new base classes describing specialized instrument components were standardized. The portfolio of general base classes was enlarged. This includes specializations of the existing base class \verb|NXprocess| (among others, for peak fitting (\verb|NXfit|) and instrument calibrations (\verb|NXcalibration|)) and base classes for computational geometry. In order to prepare for a constant extension of NeXus' range, we introduced an application definition for generic measurements (\verb|NXsensor_scan|) which models experiments where an arbitrary signal is recorded while another arbitrary parameter is swept. This can, for example, be specified for Scanning Probe Microscopy (\verb|NXspm|), with specializing definitions for Atomic Force Microscopy (\verb|NXafm|), Scanning Tunneling Microscopy (\verb|NXstm|) and Scanning Tunneling Spectroscopy (\verb|NXsts|). \verb|NXsensor_scan| and derived definitions are currently under discussion and not yet standardized.\newline

The formal standardization procedure respected the constitution of the NeXus International Advisory Committee (NIAC) \cite{NeXusNiac}. This includes open discussion and peer review within the community and refactoring of the data model based on technical adaptions. Finally, acceptance into the official standard is contingent on a positive vote by the NIAC. Since the NXDL release v2025.11, the definitions above are certified, which creates trust and reliability for all stakeholders in science. This set of modifications is part of the latest NeXus release \cite{NexusRelease2026}. This reaches far beyond the X-ray, neutron, and muon science communities. These new and deep domain-specific application definitions cover a broad range of methods in their respective scientific communities. One example is the APM community, which recommended \verb|NXapm| as a future standard for the field \cite{Gault2024}.\newline

%Each application definition achieves this coverage using the same shared set of definitions. 

% \subsection{NeXus Ontology Version 2}
%\dbg{1.75 - Sandor}
For achieving a unified overarching data space, one has to connect to other semantic concepts and avoid isolated solutions. In this spirit, the NeXus schema can be linked to semantic web technologies  \cite{BernersLee1999,Allemang2011,SemanticWeb2024}, enabling connections to further semantic descriptions \cite{Valdestilhas2023,Delnostro2024,BeygiNasrabadi2025}.
%NeXus Ontology Version 1 \dbg{citeNexusOntologyVersionOne} had limited modeling capabilities.
%Groups are flattened to their super base classes and represented as ontology classes. Fields are modeled as object properties. No Attributes are modeled at all. This limited structure restricts semantic expressivity and makes it difficult to reference specific parameterized instances or relationships.
Version 2 of the NeXus Ontology offers a formally structured OWL representation of all NeXus vocabulary terms. These are all concepts defined in the NeXus definitions, the NeXus unit categories, and data types. Each concept is assigned a URI and represented as an individual OWL class. This results in a rich ontology with over 8,500 classes. For a more detailed description, the reader is referred to the OWL artifacts and their documentation \cite{NeXusW3IDl}.\newline

The development of the NeXus Ontology enables connections to other ontologies. As an example, the NeXus Ontology and its application definitions are imported in the ESRF Experimental Techniques ontology (ESRFET), an ontology of experimental techniques used at the European Synchrotron Radiation Facility (ESRF) \cite{EsrfEtOntology}. ESRFET acts as a semantic hub and brings together concepts from the NeXus Ontology and the Photon and Neutron Experimental Techniques Ontology (PaNET) \cite{PanetOntology}. Thereby, NeXus application definitions (e.g., \verb|NXmpes_arpes|) are related to corresponding ESRF experimental techniques and, where appropriate, linked to corresponding PaNET concepts. This linking allows semantic querying of NeXus data using either of the ontologies, benefiting from this contextualization of concepts. This proof-of-concept shows that the originally schema-based NeXus format can be densely integrated into the semantic web framework using the NeXus Ontology. This mapping connects NeXus-specific experiment metadata with a shared, cross-institutional classification system, enhancing the potential for metadata interoperability and semantic querying across experimental platforms.\newline%\dbg{MISSING: Heiko and Tanmay, can we get a better example here?}\newline

% \subsection{NOMAD integration}
Highly structured data like NeXus files are particularly valuable when stored in open repositories, often being domain-agnostic \cite{Foster2011,Brandt2021,Zenodo2013,Vierkant2019}. However, our goal is to enable researchers to an almost effortless transition to domain-specific and yet method-overarching platforms where they can immediately compare and analyze data alongside other datasets and make it available as a resource for AI applications. NOMAD is an RDM platform for materials science and condensed matter physics, including data from theory and experiments, developed within the FAIRmat consortium \cite{Ghiringhelli2017a,Scheffler2022,Scheidgen2023}. NOMAD emphasizes semantically rich scientific (meta)data and interoperability, including theoretical data and fabrication protocols, hence domains that are not covered by NeXus. We report on the seamless integration of the NeXus data standard into NOMAD. \newline

\begin{figure}[!ht]
\centering
\includegraphics[width=\textwidth]{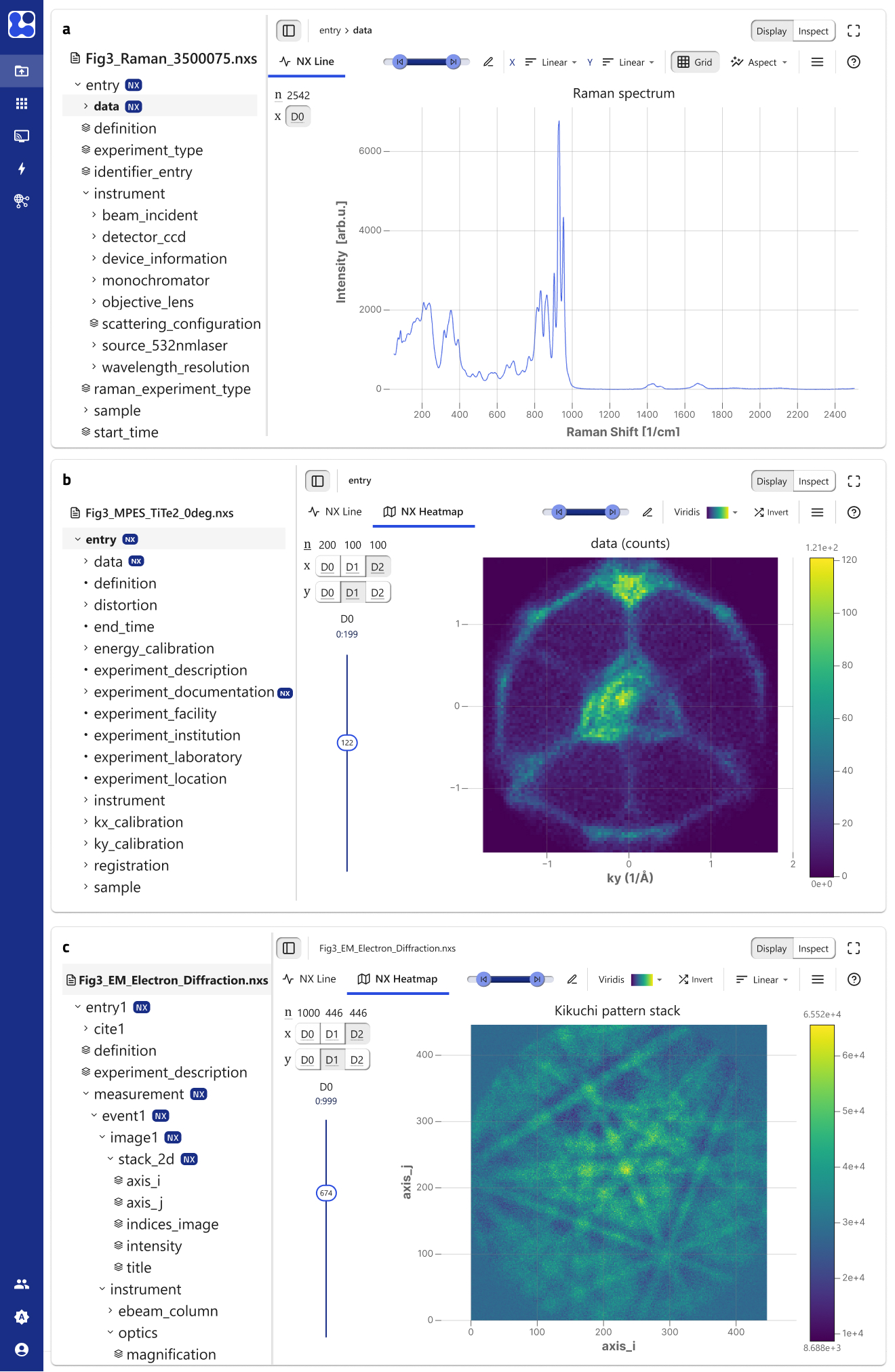} % 3
\caption{NeXus data and their appearance in NOMAD a) Raman spectroscopy, b) angle-resolved photoemission spectroscopy, c) electron diffraction. The data and metadata follow the NeXus application definitions allowing generic and interactive software functionality without needing to adapt to the specific dataset. This additional explorability becomes visible in c) when compared to the repository where the data were originally reported \cite{Docherty2026}.}
\label{fig:nexusexamples}
\end{figure}

At the core of NOMAD’s data handling capabilities is its schema-based representation of scientific metadata (called ``NOMAD Metainfo" \cite{Ghiringhelli2017a,Ghiringhelli2023}). Every data item in NOMAD is attached to a concept defined in NOMAD Metainfo. For the representation of complex experiments, we extended  Metainfo with the NeXus schema. This complete terminology mapping is implemented in the NOMAD plugin \verb|pynxtools| \cite{Shabih2026, Scheidgen2023}. The scientists can use \verb|pynxtools| to parse NeXus data into NOMAD. Through its NOMAD parser, it extracts measured data and their metadata from NeXus files and populates corresponding NOMAD entries in the Metainfo schema. NOMAD preserves the structural semantics of the NeXus ontology, allowing ontology-aligned queries through NOMAD’s API and user interface. Figure \ref{fig:nexusexamples} illustrates this integration for datasets using different NeXus application definitions in NOMAD. It demonstrates how the standardized NeXus representation enables technique-independent visualization and interactive exploration. The datasets are published in NOMAD as a dedicated data publication accompanying this work \cite{NexusPaperUpload}.\newline

\begin{figure}[!ht]
\centering
\includegraphics[width=\textwidth]{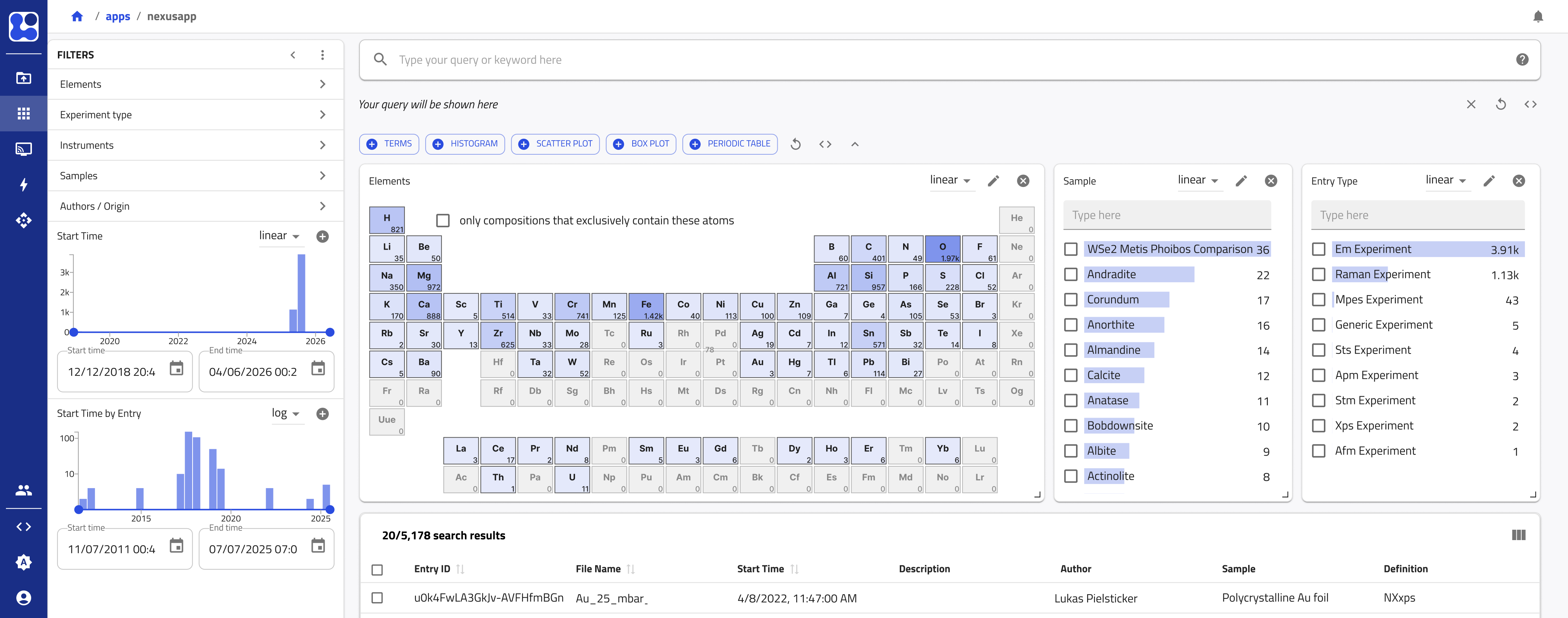} % 4
\caption{Representation of NeXus data in a search dashboard in NOMAD. Through the app in the graphical user interface, all NeXus data in NOMAD can be searched and filtered for and visualized. Individual entries are visualized using \texttt{h5web} \cite{HfiveWeb} as shown in Figs. \ref{fig:nexusmapping} and \ref{fig:nexusexamples}.}
\label{fig:nexusapp}
\end{figure}

Beyond preserving the original NeXus structure, several metadata quantities are normalized to a common representation shared with other domains in NOMAD. These include quantities commonly used in NOMAD for search and visualization \textemdash{} for example, \verb|entry_type|, \verb|start_time|, \verb|elements|, or \verb|method|. This normalization allows searching and comparing data from various sources (for example, from experiment and theory), facilitating inter-domain data exploration, a key aspect of the FAIR principles \cite{Wilkinson2016,Jacobsen2020}. The interactive visualization of NeXus datasets in NOMAD is powered by \verb|h5web| \cite{HfiveWeb}, which is deeply integrated into NOMAD’s interface. Users can inspect hierarchical dataset structures, metadata attributes, and data arrays, which is particularly useful for understanding raw experimental outputs and verifying data integrity. These technical features enable NOMAD users to do powerful domain-specific, yet convenient searches through all their measurement data. The NeXus App, as shown in Figure \ref{fig:nexusapp}, brings commonly used search filters for NeXus data directly into the NOMAD user interface. These include searches by semantic concepts, specific values, and value ranges. The search engine supports both text search and semantic queries that also resolve inheritance chains. This allows interoperable searches across different experimental domains (using the NeXus base classes), but restricted queries using a specific application definition are also possible.\newline

%A distinguishing feature of NOMAD’s NeXus integration is the ability to extract and render experimental workflows. NOMAD’s workflow normalizer processes NeXus elements such as \verb|NXentry|, \verb|NXdata|, and \verb|NXprocess|, and maps them into a graph representation of the experiment\cite{NomadWorkflowVis}.\newline
%NOMAD provides an interactive interface for exploring experimental sequences \textemdash{} from data acquisition through analysis steps to the experiment's evaluation \cite{NomadWorkflowVis}.\newline

%The concepts \verb|NXem.ENTRY| and \verb|NXapm.ENTRY| definitions both extend the base class \verb|NXentry|. Therefore, the field \verb|start_time| (which appears specialized in both \verb|NXem| and \verb|NXapm|) can be found using a unified conceptual filter (\verb|data.Root.ENTRY.start_time__field|).
%While this allows interoperable searches across different experimental domains, the ability to restrict queries to a specific application definition is still preserved by using fields like \verb|data.Root.ENTRY.definition__field| or the \verb|entry_type| derived during normalization.\newline

\verb|pynxtools| includes an ontology service that loads and reasons over OWL ontologies. %\cite{Lamy2017}. 
When data following an application definition is ingested, NOMAD uses the ontology service to infer and index relevant terms from the linked ontology. Here, we demonstrate this solution using the linkage of the NeXus ontology with the ESRFET and PaNET ontologies. Thereby, researchers can locate datasets not only by exact experiment type but also by ontology-defined technique categories. Hence, as PaNET defines small-angle neutron scattering (SANS) as a subset of scattering experiments, a search for the latter also returns data for the SANS.\newline

In addition to the graphical interface, all search functionality (including the ontology service) is exposed via NOMAD’s RESTful API \cite{NomadApiDocs}, facilitating programmatic access and allowing integration with external analysis platforms or laboratory information systems. This ensures that the NeXus-NOMAD integration not only serves the user through the graphical user interface, but also supports automated workflows and, eventually, artificial-intelligence-driven research.\newline

% This alignment marks a significant step toward achieving FAIR and interoperable experimental metadata.

%\section{Methods}\label{Methods}
%\dbg{ADD}

\section{Discussion}\label{Discussion}

%Note that this does not mean that experimental data expressed in NeXus format are necessarily made available as knowledge graphs \cite{Hogdan2021,Kejriwal2021,Vogt2025b}.\newline
%\dbg{may some more refs on knowledge graphs}.

Today, data stored in the field of solid-state physics and materials science is quite fragmented, because research is often organized in small groups and little benefit has been seen from data standards. This situation is currently changing as scientists become aware of the advantages of standards: (i) interoperability of data within collaborations, but also with data from other sources, (ii) sophisticated community software tools for advanced analysis, and (iii) the realization that the lack of large amounts of suitable data is the biggest obstacle to the use of AI methods. Standards like the NeXus data format support the scientists and generate trust that data are ready for reuse. Tools that easily translate data into NeXus became available, like \verb|pynxtools| and NOMAD CAMELS \cite{Fuchs2024}.
%\cite{Sardana,Bluesky,PerezPonce,Patel2025}.
From experience, instrument providers also gain trust in such formats and start to deliver their data respecting community standards. NeXus contains the full metadata even without referring to different sources, this is why NeXus datasets can be uploaded on unspecific repositories like Zenodo \cite{Zenodo2013}, Globus \cite{Foster2011}, Dataverse \cite{King2007}, Figshare \cite{Hahnel2020}, or on structured platforms like NOMAD, the latter of which recognizes the metadata fully.\newline

For organizing interoperability, suitable software tools are necessary. Using the semantic web technology stack \cite{SemanticWeb2024}, references are employed to weave semantically enriched data from various sources into an information network. We see, however, little usage of these tools in our community.
%\replaced{However, these approaches often remain difficult to adopt in practical experimental workflows, motivating more directly applicable solutions.}{We see, however, little acceptance to this concept in our community.} \dbg{discuss! also NOMAD is an information network, we should not play two approaches against one another} 
A complementary approach within RDM is the data management platform idea, pursued by NOMAD and other platforms \cite{King2007, Foster2011, Zenodo2013}, where data of different origin can be concentrated in a central cloud service. In particular, NOMAD concentrates on a joint operation for synthesis, experiment, and theory. Typically, the data models used in such platforms are primarily designed for internal use and therefore remain tightly coupled to the respective system. The major progress reported in this manuscript is that the rigorous NeXus data schema supports a lossless transfer between platforms and other architectures. Hence, when the experiment is performed, the user does not have to decide where the data will be reused. Mechanisms can be created such that NeXus data stored elsewhere can be read into other platforms without being copied. This concept, important for large datasets, is enabled by the identifier feature that we added. Even if such a system uses a different data model, the NeXus Ontology provides a semantic interoperability layer for mapping between concepts used in different contexts.\newline

NOMAD takes full advantage of these new capabilities of NeXus, such that scientists can immediately work with the data. Many colleagues prefer as a first step a custom deployment on premises using NOMAD Oasis \cite{Scheidgen2023}, which has the full functionality of NOMAD for organizing the data in a private well-controlled data space like their own lab or institute. Experimental data can then immediately be analyzed with the full NOMAD toolkit before it may be transferred to the open science space. Overall, the user can now expect a working software concept in which there is true and immediate benefit when choosing the NeXus community standard for describing experimental data. On NOMAD, they appear jointly together with vast amounts of computational data representing millions of materials. For the latter it has already been demonstrated that large language models and artificial intelligence can be trained on the data, allowing for meaningful predictions of structure, properties, and thus accelerated materials discovery \cite{Antunes2024, Maqsood2025, Otyepka2025}. The NeXus/NOMAD workflow enables an efficient upload of homogenized data from experiments, which will boost data-driven science.

\section{Conclusions \label{Conclusion}}
In conclusion, NeXus continues to develop as a reliable standard, now extended and refined to cover a broader range of materials science experiments. This trusted standard prevents fragmentation and promotes sustainability from the outset, ensuring that data and software remain usable and meaningful over time. By uniting researchers around shared conventions, NeXus lowers barriers to participation in the RDM ecosystem and in turn increases the number of homogenized datasets, which is the bottleneck for AI-driven analysis and LLM-assisted semantic reasoning. NeXus has been developed to be a contact point between scientists from the physics, materials science, and chemistry communities, ontology-driven initiatives, and RDM platforms. NeXus is now prepared to extend even more actively using the building blocks that we presented. We invite the community to contribute.

\backmatter

\section*{Data Availability}
All data supporting the findings of this study are available on the NOMAD platform \cite{NexusPaperUpload} under the Creative Commons Attribution 4.0 International (CC BY 4.0) license.

\section*{Code Availability}
The software used in this work is publicly available on GitHub under the Apache License 2.0: \texttt{pynxtools} (\url{https://github.com/FAIRmat-NFDI/pynxtools}) and NOMAD (\url{https://github.com/FAIRmat-NFDI/nomad}). Both software packages are described in peer-reviewed publications \cite{Shabih2026, Scheidgen2023}.

\section*{Competing Interests}
The authors declare no competing interests.

\section*{Author contributions}
% Now using CRedit, https://credit.niso.org/
Conceptualization: MKue, LP, FD, SB, CK and HW. Methodology: MKue (\verb|NXem|, \verb|NXapm|, \verb|NXcg| and \verb|NXmicrostructure|); LP, FD, WH, and LR (\verb|NXmpes|, \verb|NXmpes_arpes| and \verb|NXxps|); RH and CS (\verb|NXoptical_spectroscopy| and \verb|NXraman|); CE, TH, FD and CS (\verb|NXellipsometry|); RM, TH, SB (\verb|NXspm|, \verb|NXsts| and \verb|NXafm|). Software: LP (technical implementation and pull request handling); MS and LH (initiation of NOMAD integration);  MKue, FD, RM, SS and SB. Validation: AB, PC, HB, BW, RO, PJ, FS, WdN and PM (review of new and updated domain-specific definitions under NIAC). Formal analysis: LP, SB, TK, GK, MKri and HW (updated NeXus Ontology and its connection to the PaNET and ESRFET ontology). Writing – original draft: SB, LP, HW and MKue. Writing - figures: BG, LP, MKue, RM, HW. Writing – review \& editing: all authors. Project administration: LP, MKue, SB, HW, CK and CD. Supervision: further senior authors (see author list). Funding acquisition: further senior authors (see author list).

\section*{Funding}
The work is funded by the Deutsche Forschungsgemeinschaft (DFG, German Research Foundation) - project 460197019 (FAIRmat).
The authors acknowledge the OSCARS project, which has received funding from the European Commission’s Horizon Europe Research and Innovation programme under grant agreement No. 101129751. ASB is supported by US NIH grant R24GM154040. This work includes software produced by UChicago Argonne, LLC under Contract No. DE-AC02-06CH11357 with the Department of Energy. RO was supported by the U.S. Department of Energy, Office of Science, Basic Energy Sciences, Materials Sciences and Engineering Division.

%\item Conflict of interest/Competing interests (check journal-specific guidelines for which heading to use)
%\item Ethics approval and consent to participate
%\item Consent for publication
%\section*{Data availability}
%\dbg{Maybe obsolete as no specific data associated with this work?}
%\section*{Code availability}
%\dbg{Maybe obsolete as already mentioned in the text?}

\noindent
%If any of the sections are not relevant to your manuscript, please include the heading and write `Not applicable' for that section. 

%editorial policies

%appendices


\bibliography{sn-bibliography}% common bib file
\end{document}